\documentclass[11pt,a4paper]{article}

\usepackage[T1]{fontenc}
\usepackage{lmodern}
\usepackage[margin=1in]{geometry}
\usepackage{amsmath,amssymb,amsthm}
\usepackage{microtype}
\usepackage[backend=biber,style=alphabetic, maxalphanames=100, maxbibnames=100]{biblatex}
\usepackage{physics}
\usepackage[colorlinks=true,allcolors=blue]{hyperref}

\newcommand{\D}{\mathsf{D}}
\newcommand{\R}{\mathsf{R}}
\newcommand{\Q}{\mathsf{Q}}
\newcommand{\psQ}{\mathsf{psQ}}

\newcommand{\range}{\mathrm{range}}
\newcommand{\adeg}{\widetilde{\deg}}
\DeclareMathOperator{\bs}{bs}

\newtheorem{theorem}{Theorem}[section]
\newtheorem{lemma}[theorem]{Lemma}
\newtheorem{corollary}[theorem]{Corollary}
\theoremstyle{definition}

\title{A Note on Quantum Pseudodeterminism for Total Search Problems}
\author{
  Arkadev Chattopadhyay\thanks{\href{mailto:arkadev.c@tifr.res.in}{\nolinkurl{arkadev.c@tifr.res.in}}}\\[2pt]
  {\small TIFR Mumbai}
  \and
  Rishab Hariharan\thanks{\href{mailto:rph22ms045@iiserkol.ac.in}{\nolinkurl{rph22ms045@iiserkol.ac.in}}}\\[2pt]
  {\small IISER Kolkata}
}
\date{\today}

\begin{document}
\maketitle

\begin{abstract}
    We show that if a quantum pseudodeterministic query algorithm solves a total search problem using $q$ queries, then there exists a deterministic query algorithm solving the same problem using at most $O(q^4)$ queries. This follows from our observation that Midrij\={a}nis' bound on deterministic query complexity can be extended to real functions on the Boolean cube. Our bound improves the bound of Aaronson, Gur and Li~\cite{agl} and is tight up to polylogarithmic factors.
\end{abstract}

\section{Introduction}

Consider a search problem given by a relation $R \subseteq \mathcal{X} \times \mathcal{Y}$. Let $R_\mathcal{X} = \{ x \in \mathcal{X} : \exists y \in \mathcal{Y} \text{ such that } (x, y) \in R \}$ be the set of promised inputs, and let $R(x) = \{y \in \mathcal{Y} : (x, y) \in R\}$ be the set of valid outputs given an input $x \in R_\mathcal{X}$. A relation $R$ is called total if $R_\mathcal{X} = \mathcal{X}$. A bounded-error algorithm solves the search problem $R$ if, when given a promised input $x \in R_\mathcal{X}$, the algorithm outputs a valid $y \in R(x)$ with probability at least $2/3$. Following Gat and Goldwasser \cite{gg}, we say that a bounded-error algorithm $\mathcal{A}$ solving the search problem $R$ is \emph{pseudodeterministic} if there exists a function $g \colon R_\mathcal{X} \to \mathcal{Y}$ such that the following is satisfied for all $x \in R_\mathcal{X}$:  $(x,g(x)) \in R$, and $\Pr[\mathcal{A}(x) = g(x)] \geq 2/3$. We call $g$ the canonical function associated to $\mathcal{A}$. Henceforth, we take $\mathcal{X} = \{0, 1\}^n$. 

Here we are working with the query model of computation. In particular, the algorithm is given oracle access to the input $x$, and the cost of the algorithm is the number of queries made to the input in the worst case. The input is indexed by $\lceil \log n \rceil$ bits, and the oracle works as
\begin{equation*}
O_x \ket{i, b, w} = \ket{i, b \oplus x_i, w}
\end{equation*}
where $i \in \{0, 1\}^{\lceil \log n \rceil}$ is the state of the query register, $b \in \{0, 1\}$ is the target bit, and $w$ represents the state of the workspace register. In the quantum case, $O_x$ extends linearly over the whole space and is unitary. The cost of the optimal algorithm is called the query complexity of the problem. Let $\D(\cdot)$ refer to deterministic query complexity, $\R(\cdot)$ refer to bounded-error randomized query complexity, $\Q(\cdot)$ refer to bounded-error quantum query complexity, and $\psQ(\cdot)$ refer to (bounded-error) quantum pseudodeterministic query complexity. 

It was shown by Aaronson et al~\cite{abkr} that $\D(f) = O(\Q(f)^4)$. 
Recently, Aaronson, Gur and Li~\cite{agl} showed that for a total search problem $R$, $\D(R) = O(\psQ(R)^5 \log n)$. To get their bound, those authors first upper bound the size of the range of the function $g$ associated with the quantum pseudodeterministic algorithm by $n^{O(\psQ(R))}$, invoking a quantum information theoretic argument. Then, they view the quantum algorithm as computing $t = O(\psQ(R)\log n)$ Boolean functions, one for each bit encoding the output of the algorithm. Finally, the deterministic algorithm simulates the quantum algorithm by sequentially computing each of those $t$ Boolean functions. It follows from the result of \cite{abkr} that the cost of computing deterministically each such Boolean function  is $O(\psQ(R)^4)$, which yields a total cost of $O(\psQ(R)^5 \log n)$.

In this short note, we improve the deterministic simulation cost of quantum pseudodeterministic algorithms solving a total search problem $R$. We show that $\D(R) = O(\psQ(R)^4)$. Our quartic bound is tight up to polylogarithmic factors as witnessed by the total pointer function family defined in~\cite{aabk}. Our key observation is that a deterministic query algorithm by Midrij\={a}nis for computing Boolean functions, in fact, readily extends  to computing real functions. A simple combination of this with other well known classical results from query complexity allows us to avoid any dependence on the ambient dimension $n$ for our simulation cost. 

\section{The quartic bound}

It is known that every real valued function over the Boolean cube, $g \colon \{0, 1\}^n \to \mathbb{R}$, has a unique multilinear polynomial representation in $x_1, \dots, x_n$ over $\mathbb{R}$. The monomial basis that we will use here is the De Morgan basis, where to each subset $S \subseteq [n]$, we associate the multilinear monomial $\prod_{i \in S}x_i$.
As is customary, we view Boolean functions as a special class of functions in this context. 

We recall some well-studied notions. We define $\deg(g)$ to be the degree of the unique multilinear polynomial representing $g$. We define approximate degree by $\adeg(g) = \min_h \deg(h)$ where the minimum is taken over real polynomials $h \colon \{0, 1\}^n \to \mathbb{R}$ that approximate $g$ pointwise up to error $1/3$, i.e., $\abs{g(x) - h(x)} \leq 1/3$ for all $x \in \{0, 1\}^n$. We will need the two following results from earlier work on the approximate degree of Boolean functions.

\begin{theorem}[Aaronson et al. \cite{abkr}] \label{thm-deg-apprx-degree}
For every total Boolean function $f$, we have $\deg(f) = O\big(\adeg(f)^2\big)$.
\end{theorem}

Using the above relationship, we observe that the relationship between degree and quantum query complexity of total Boolean functions extends readily to total real valued functions.

\begin{lemma} \label{lemma:degree-query}
For every total real valued function $g:\{0,1\}^n \to \mathbb{R}$, we have $\deg(g)= O(\Q(g)^2)$.
\end{lemma}

\begin{proof}
For each $y \in \range(g)$, define the indicator function 
$g_y \colon \{0, 1\}^n \to \{0, 1\}$ as follows: $$g_y (x) = \begin{cases} 1 &\text{ if } g(x) = y, \\ 0 &\text{ otherwise.} \end{cases}$$ 
Since $g = \sum_y y g_y$, we have $\deg(g) \leq \max_y \deg(g_y)$. Now, for any bounded-error quantum query algorithm that successfully computes $g$, by the same argument as in the Boolean case~\cite{beals}, we have $\adeg(g_y) \leq 2 \Q(g)$ for every $y \in \range(g)$. Thus, $\deg(g) = \max_y O(\adeg(g_y)^2) = O(\Q(g)^2)$, where in the first equality we invoke Theorem~\ref{thm-deg-apprx-degree} on each $g_y$. 
\end{proof}

We say that a real valued function $g$ is sensitive to a block $B \subseteq [n]$ at input $x$ if $g(x) \neq g(x \oplus 1^B)$. The block sensitivity at input $x$, $\bs(g, x)$, is defined to be the maximum integer $t$ for which there exist $t$ disjoint sensitive blocks at $x$. We define the block sensitivity of $g$ by $\bs(g) = \max_x \bs(g, x)$. 

\begin{lemma}  \label{lemma:block-sens-to-quantum-qury}
For every total real valued function $g:\{0,1\}^n \to \mathbb{R}$, we have $\bs(g)= O\big(\Q(g)^2\big)$.
\end{lemma}

\begin{proof}
At an input $x$, a block is sensitive for $g$ if and only if it is also sensitive for $g_{g(x)}$, and so $\bs(g) \leq \max_x \bs(g_{g(x)}, x) \leq \max_x O(\adeg(g_{g(x)})^2) = O(\Q(g)^2)$. In the second inequality we use the fact that $\bs(f) \leq 6 \adeg(f)^2$ for total Boolean functions $f$~\cite{nisan}.
\end{proof}

Now, we show that Midrij\={a}nis' deterministic query bound $\D(f) \leq \deg(f) \bs(f)$~\cite{mid} also holds for functions with a  larger range. We do this by observing that the query algorithm that Midrij\={a}nis devised works essentially unchanged for real valued functions as well.

\begin{theorem}  \label{thm:deterministic-query}
    For every total function $g \colon \{0, 1\}^n \to \mathbb{R}$, we have $\D(g) \leq \deg(g) \bs(g)$.
\end{theorem}
\begin{proof}
We perform queries successively in levels. At some level, consider the restriction of $g$ by the queries made so far. If this restriction $g\restriction_\rho$ is constant, then we output the value and halt. Otherwise we pick a monomial of maximum degree in the polynomial representation of $g\restriction_\rho$, i.e., a \emph{maxonomial}, query all its variables, and then further restrict $g\restriction_\rho$ accordingly. We repeat this procedure till the restriction obtained is constant. It is clear that at each level we perform at most $\deg(g)$ queries.

It remains to be shown that the algorithm goes through at most $\bs(g)$ levels of querying. Fix an input $x$ and a certain level with $g\restriction_\rho$ being the current restriction. Upon picking a maxonomial, restrict the remaining variables that are not present in the maxonomial to their values in $x$. Note that the maxonomial survives under this restriction, and we are left with a nonconstant polynomial. In particular, there exists some assignment of values to the variables $S$ in the maxonomial that changes the value of $g$ from $g(x)$. The set $B \subseteq S$ of indices where this assignment differs from $x$ is a sensitive block at $x$. The subsets of variables queried at each level are disjoint, and so the blocks are also disjoint. Thus, by definition of block sensitivity, there can be at most $\bs(g, x)$ levels on input $x$. Maximizing over $x$ gives $\D(g) \leq \deg(g) \bs(g)$. 
\end{proof}

Now the quartic relationship between deterministic and quantum pseudodeterministic query complexity for total search problems follows.

\begin{corollary}
    For a total search relation $R \subseteq \mathcal{X} \times \mathcal{Y}$, we have $\D(R) = O(\psQ(R)^4)$.
\end{corollary}
\begin{proof}
    Consider the canonical function $g$ associated to an optimal quantum pseudodeterministic algorithm solving $R$. Without loss of generality, we have $g \colon \mathcal{X} \to \mathbb{R}$. Therefore,
    \begin{equation*}
    \D(R) \leq \D(g) \leq \deg(g) \bs(g) = O(\Q(g)^4) = O(\psQ(R)^4),
    \end{equation*}
    where the second inequality uses Theorem~\ref{thm:deterministic-query} and the next equality uses Lemmas~\ref{lemma:degree-query} and \ref{lemma:block-sens-to-quantum-qury}.
\end{proof}

\section{Acknowledgements}
The first author is supported by the Department of Atomic Energy, Govmt. of India, under project \#RTI4014, a Google India Faculty Award, and a Microsoft research grant. The second author is grateful for the hospitality of STCS at TIFR. The work reported here happened during the second author's visit to TIFR Mumbai.

\printbibliography

@misc{mid,
  author   = {Midrijanis, Gatis},
  title    = {Exact Quantum Query Complexity for Total Boolean Functions},
  year     = {2004},
  note     = {arXiv:quant-ph/0403168},
  url      = {https://arxiv.org/abs/quant-ph/0403168}
}

@article{aabk,
  author       = {Ambainis, Andris and Balodis, Kaspars and Belovs, Aleksandrs and Lee, Troy and Santha, Miklos and Smotrovs, Juris},
  title        = {Separations in Query Complexity Based on Pointer Functions},
  journaltitle = {Journal of the ACM},
  year         = {2017},
  volume       = {64},
  number       = {5},
  eid          = {32},
  doi          = {10.1145/3106234},
  url          = {https://arxiv.org/abs/1506.04719}
}

@inproceedings{agl,
  author    = {Aaronson, Hugo and Gur, Tom and Li, Jiawei},
  title     = {Pseudo-Deterministic Quantum Algorithms},
  booktitle = {ICALP},
  year      = {2026},
  pages     = {3:1--3:22},
  doi       = {10.4230/LIPIcs.ICALP.2026.3},
  url       = {https://arxiv.org/abs/2602.17647}
}

@inproceedings{abkr,
  author    = {Aaronson, Scott and Ben-David, Shalev and Kothari, Robin and Rao, Shravas and Tal, Avishay},
  title     = {Degree vs. Approximate Degree and Quantum Implications of {Huang}'s Sensitivity Theorem},
  booktitle = {STOC},
  year      = {2021},
  pages     = {1330--1342},
  doi       = {10.1145/3406325.3451047},
  url       = {https://arxiv.org/abs/2010.12629}
}

@article{beals,
  author       = {Beals, Robert and Buhrman, Harry and Cleve, Richard and Mosca, Michele and de Wolf, Ronald},
  title        = {Quantum Lower Bounds by Polynomials},
  journaltitle = {Journal of the ACM},
  year         = {2001},
  volume       = {48},
  number       = {4},
  pages        = {778--797},
  doi          = {10.1145/502090.502097},
  url          = {https://arxiv.org/abs/quant-ph/9802049}
}

@article{nisan,
  author       = {Nisan, Noam and Szegedy, Mario},
  title        = {On the Degree of {Boolean} Functions as Real Polynomials},
  journaltitle = {Computational Complexity},
  year         = {1994},
  volume       = {4},
  number       = {4},
  pages        = {301--313},
  doi          = {10.1007/BF01263419},
  url          = {https://doi.org/10.1007/BF01263419}
}

@article{gg,
  author       = {Eran Gat and
                  Shafi Goldwasser},
  title        = {Probabilistic Search Algorithms with Unique Answers and Their Cryptographic
                  Applications},
  journal      = {Electron. Colloquium Comput. Complex.},
  volume       = {{TR11-136}},
  year         = {2011},
  url          = {https://eccc.weizmann.ac.il/report/2011/136},
  eprinttype    = {ECCC},
  eprint       = {TR11-136},
  bibsource    = {dblp computer science bibliography, https://dblp.org}
}

\end{document}